\documentclass[reprint,superscriptaddress,aps,prb]{revtex4-2}

\usepackage{graphicx}
\usepackage{hyperref}
\usepackage{changes}
\usepackage{makerobust}
\usepackage{xcolor}
\usepackage{amsmath}
\usepackage{amssymb}
\usepackage{mathtools}
\usepackage{braket}
\usepackage{bm}
\usepackage{comment}
\usepackage[capitalize]{cleveref}

\usepackage{orcidlink}

\DeclareFontEncoding{LS1}{}{}
\DeclareFontSubstitution{LS1}{stix}{m}{n}
\DeclareSymbolFont{stixletters}{LS1}{stix}{m}{it}
\DeclareMathAccent{\cev}{\mathord}{stixletters}{"91}
\DeclareMathAccent{\vec}{\mathord}{stixletters}{"92}
\DeclareMathAccent{\vecev}{\mathord}{stixletters}{"95}

\newcommand{\bvec}[1]{\boldsymbol #1}
\begin{document}

\title{Disentangling the Origin of the Gap Structure in Fluctuation-Driven Superconductors}
\author{Jonas B.~Profe\,\orcidlink{0000-0003-3399-1341}}
\email{Profe@itp.uni-frankfurt.de}
\affiliation{Institute for Theoretical Physics, Goethe University Frankfurt,
Max-von-Laue-Straße 1, D-60438 Frankfurt a.M., Germany}
\author{Olivier~Gingras\,\orcidlink{0000-0003-3970-6273}}
\email{ogingras@flatironinstitute.org}
\affiliation{Center for Computational Quantum Physics, Flatiron Institute, 162 Fifth Avenue, New York, New York 10010, USA}
\affiliation{Université Paris-Saclay, CNRS, CEA, Institut de physique théorique, 91191, Gif-sur-Yvette, France}
\author{Roser Valentí\,\orcidlink{0000-0003-0497-1165}}
\affiliation{Institute for Theoretical Physics, Goethe University Frankfurt,
Max-von-Laue-Straße 1, D-60438 Frankfurt a.M., Germany}

\date{\today}
\begin{abstract}
Understanding unconventional superconductors remains a central challenge in  condensed matter physics. 
A fundamental question is what determines the symmetry of the superconducting order in a material and how targeted material modifications can stabilize desired superconducting orders. 
In this paper, we analyze how the interplay between the effective pairing interaction and the electronic structure governs the superconducting order arising from fluctuation-mediated attraction. 
For this purpose, we examine the linearized gap equation and disentangle how its constituent components determine the ordered state. By constructing eigenfunctions of the pairing vertex in fluctuation-driven scenarios, we transform the gap equation into a rapidly convergent block-diagonal form, substantially reducing the computational cost of diagonalization. For sufficiently symmetric single-band models, we find that the pairing vertex can only select the spin-symmetry, but not the spatial symmetry of the gap, which is instead determined by the particle-particle propagator. An extension to multi-orbital systems is straightforward, however, the orbital degrees of freedom prevent general analytic results. Our approach enables more efficient gap-equation solvers and provides insight into how model modifications influence the resulting order.
\end{abstract}

\maketitle

\section{Introduction}

Determining the necessary mechanisms behind unconventional superconductivity is one of the central unresolved questions in condensed matter physics~\cite{RevModPhys.84.1383, sigrist1991phenomenological}. In many materials in which unconventional superconductivity is observed, its emergence is often explained through the competition between different ordering tendencies~\cite{RevModPhys.84.1383}. This proximity to another phase suppressed by an external parameter, such as doping or pressure, is often taken as a hint that the attraction is mediated by the short-range fluctuations of the suppressed ordered state~\cite{PhysRevB.34.6554,Scalapino}. Such fluctuations are the leading theory to explain the superconducting state in many systems such as heavy-fermion~\cite{Mathur1998, Coleman2007, RevModPhys.81.1551}, cuprate~\cite{bednorz1986possible, plakida2010high}, iron-based~\cite{Kamihara2008, Chubukov2012, Fernandes2022} and nickelate~\cite{PhysRevB.101.041104, Wang2024} superconductors. However, while this theory is appealing, other mechanisms are not ruled out~\cite{PhysRevLett.105.246404}.

Beyond identifying the mechanism leading to the attractive interactions, a second challenge is the theoretical prediction of the ordered states. Here, the result often depends on details of the calculation, such that different orderings are predicted in different calculations. A recent example of this is the case of the nickelates, for which both $d$-wave~\cite{DiCataldo2024, PhysRevB.109.235126, PhysRevB.108.L201121,PhysRevB.109.104508, PhysRevLett.129.077002} and $s_{\pm}$-wave~\cite{PhysRevB.108.165141, PhysRevB.109.104508, PhysRevLett.129.077002, PhysRevLett.132.146002, PhysRevLett.134.076001,Zhang2024,ncbf-9b8m} superconductivity have been theoretically predicted. Another example for such a discrepancy is Sr$_2$RuO$_4$, for which there exists literature supporting a $p$-wave, $d$-wave, $d+is$-wave, $d+ig$-wave, $d_{yz}+id_{xz}$-wave and various other superconducting states~\cite{PhysRevLett.105.136401, PhysRevB.89.220510,PhysRevResearch.5.L022058, PhysRevResearch.4.033011, PhysRevB.108.014502, PhysRevB.107.014505, Profe2024, PhysRevLett.107.277003, PhysRevB.110.054509, PhysRevLett.123.217005, PhysRevB.106.064513,palle2023constraints}. Understanding the origin of this plethora of orders is important to increase the confidence in the predictions. However, due to the complexity of the models describing the materials, along with the various numerical techniques utilized,  each with its own approximations, a direct comparison is not straightforward.

To predict the superconducting state with numerical approaches, there are two main routes one can take: The first and most direct one is to allow a non-zero order parameter to spontaneously develop, i.e.,~by performing the calculation in Nambu-space~\cite{PhysRev.117.648, Gersch2008, PhysRevB.79.214518, PhysRevLett.133.136501, Chen2017,Witt2024}. This automatically includes an anomalous self-energy which is zero in the normal state and rapidly grows when entering the ordered state. However, this route requires performing calculations at extremely low temperatures and in a larger, more complex computational space. 
The second route is more indirect: 
Here, the problem is typically approached in two stages. First, an effective low-energy interaction is computed using some numerical technique in the normal state~\cite{Vilk1997, PhysRevB.97.014530, PhysRevB.43.8044, PhysRevB.55.2122, RevModPhys.84.299, PhysRev.139.A796}. Subsequently, this effective pairing interaction is used as input for the frequently linearized gap equation~\cite{RevModPhys.62.1027,PhysRevLett.67.3448}, thereby incorporating the anomalous self-energy only \textit{a posteriori}. As an alternative, the pairing susceptibility can be examined directly~\cite{PhysRevB.110.054509}.
While the former route has clear advantages deep in the ordered phase, the two routes are equivalent in close proximity to the phase transition.

In this paper, we follow the second route and dissect the interplay between the constituents of the superconducting gap equation assuming a fluctuation-driven interaction.
We show that within this formalism, the gap equation simplifies tremendously, allowing us to understand analytically the selection of the order parameter's symmetry for simple models. For more complex models, we propose an alternative way to solve the gap equation, by deriving the exact eigenfunctions of the pairing vertex. This approach allows to transform the gap equation into a rapidly decaying block diagonal matrix equation, reducing the numerical cost of its diagonalization. 
We then apply this formalism to a simple square lattice Hubbard model, illustrating how the gap-equation solutions depend on the details of its implementation and emphasizing the importance of careful checks in certain limits.

The manuscript is organized as follows:
In Sec.~\ref{sec:analysis}, we analytically inspect the gap equation in order to identify the precise impact of its different components on the emergence of a leading superconducting state. This understanding enables us to propose compact representations for some of the constituents, which can greatly improve the efficiency of solving this equation.
In Sec.~\ref{sec:hubbard}, we utilize and apply these concepts to a simple example: the single-orbital square-lattice Hubbard model with only nearest-neighbour hopping.
We conclude in Sec.~\ref{sec:concl}.

\section{Analysis of the gap equation}
\label{sec:analysis}

In the following, we will analyze the key microscopic features that determine the form of a superconducting order parameter under the assumption that the pairing is mediated by bosonic fluctuations. Here, the aim is to use as much \textit{a priori} knowledge as possible to simplify the equations. Once we have simplified equations, we can identify how the interplay of the different terms gives rise to specific orders directly. 

Our starting point is a general $SU(2)$ symmetric low-energy lattice model of the form
\begin{equation}
    \label{eq:Ham}
    H = \sum_{12} \epsilon_{12} c^{\dagger}_{2} c_{1} + \sum_{1234} U_{1234} c^{\dagger}_{3}c^{\dagger}_{4}c_{2}c_{1}\,,
\end{equation}
where each subscript denotes an electron’s complete set of quantum numbers, including orbital, spin, and momentum, i.e., $1 \equiv (o_1,s_1,\bvec{k}_1)$, the operator $c_1$ ($c^{\dagger}_1$) annihilates (creates) an electron in the state $\ket{1}$, $\epsilon_{12}$ is the $\bvec{k}$-diagonal dispersion matrix, and $U_{1234}$ is the interaction tensor, often approximated as local. To keep the notation simple, we will consider the single-orbital case. The general features we describe in the following are directly applicable to the multi-orbital case as well.

From the Hamiltonian, we can derive the gap equation by employing the relation between the fully dressed two-particle susceptibility $\chi^{pp}$, the pairing interaction $V^{pp}$~\cite{Bickers2004} and the non-interacting two-particle susceptibility $\chi^{0;pp}$ through the Bethe-Salpeter equation~\cite{PhysRev.84.1232}, which is given in the particle-particle channel as
\begin{equation}
    {\chi^{pp}} = \frac{{\chi^{0;pp}}}{1 - {V}^{pp}{\chi^{0;pp}}}\,,
\end{equation}
where $1$ is understood as the identity operator. Note that, from now on,  we omit the superscripts when referring to the full two-particle quantities.
Since a phase transition is signalled by a divergence of the corresponding susceptibility, we can directly extract the linearized gap equation~\cite{zhu2016bogoliubov}, focusing at zero transfer-momentum and zero transfer-energy $Q\equiv (\nu, \bvec q)=0$:
\begin{align}
    \label{eq:lin_gap_eq}
    \lambda {\Delta}(K) = & -\sum_{K'} {V}(K, K') \cdot {\chi}^{0}(K') \cdot {\Delta}(K')\,,
\end{align}
where $K \equiv (\omega, \bvec{k})$, with $\omega$ an electronic frequency.
${\Delta}$ is the superconducting gap function and $\lambda$ the corresponding eigenvalue. In practice, we search for $\lambda\rightarrow 1$.

We now proceed to dissect \cref{eq:lin_gap_eq}, examining the respective roles of the pairing interaction $V$ and the bare particle-particle susceptibility $\chi^0$ in selecting the gap function $\Delta$ with the largest eigenvalue $\lambda$. We do so by making full use of the prior knowledge we have about them.
First, in Sec.~\ref{sec:constrain_pairing}, we demonstrate that a bosonic fluctuation mediated pairing interaction $V$ has a highly constrained real-space structure, which enables us in Sec.~\ref{sec:pairing_eigbasis} to extract its eigenvectors and eigenvalues. In Sec.~\ref{sec:group_theory}, we leverage group theory to further compress those eigenstates and therefore the entire pairing vertex. Then, in Sec.~\ref{sec:analysis_loop}, we examine the interplay of the various components in the linearized gap equation within the diagonal basis of the vertex, allowing us to identify the role of each constituent in governing specific features of the gap function.

\subsection{Real-space structure of the pairing interaction}
\label{sec:constrain_pairing}

We begin by examining the structure of the effective pairing vertex $V$ in a fluctuation-driven scenario. For this purpose, we introduce the spin-independent two-particle scattering vertex function $F$, from which $V$ is constructed in the single-boson-mediated pairing formalism as
\begin{align}
    V_{1234} =& \delta_{s_1,s_4}\delta_{s_2,s_3} F(K_1, K_2, K_3) \nonumber
    \\ & - \delta_{s_1,s_3}\delta_{s_2,s_4} F(K_1, K_2, K_4)\,
    \label{eq:spinred}
\end{align}
with $K_i \equiv (\omega_i, \bvec{k}_i)$, where $\omega_i$ is a Matsubara frequency and $\bvec{k}_i$ is the crystal momentum and the fourth momentum is fixed by four-momentum conservation (time- and space-translational symmetry) $K_1+K_2=K_3+K_4$.

To simplify the notation, all calculations are performed in terms of $F$.
Furthermore, as shown in App.~\ref{app:single-boson_vertex}, assuming that the centre-of-mass of the superconducting Cooper pairs have vanishing four-momenta ($Q=0$) and that the pairing glue is given by a single-boson, the full two-particle vertex can be expressed as
\begin{align}
\label{eq:approxF}
    F(\bvec{k}, \bar{\bvec{k}}) &= C(\bvec{k} + \bar{\bvec{k}}) + D(\bvec{k} - \bar{\bvec{k}})\,,
\end{align}
where $C$ and $D$ are the effective pairing interactions resulting from the single-boson exchange process in the direct and crossed particle-hole channels. We focus our analysis on the static component, thus dropping the frequency dependence. 
The irreducible particle-particle vertex is obtained from the full two-particle vertex $F$ by subtracting the particle-particle reducible contributions. In the present approximation, these contributions amount only to a constant. Consequently, in what follows we make no distinction between the irreducible and full vertices and simply denote the particle-particle-parametrized vertex by $V$.

We emphasize that reconstructing the full vertex in spin-space by employing the fermionic crossing relations will generate momentum-swapped channels, cf.~\cref{eq:spinred}.
To further dissect the specific contributions of the normal and crossed terms, we analyze their behaviour in real-space. Fourier transforming with respect to both momenta $\bvec{k}$ 
and $\bar{\bvec{k}}$ we find that
\begin{align}
    \label{eq::PfromC}
    \mathcal{FT} \left[ X(\bvec{k} \pm \bar{\bvec{k}})\right](\bvec{r}, \bar{\bvec{r}})
    = \delta_{\bvec{r},\mp \bar{\bvec{r}}} X(\bvec{r})\,,
\end{align}
where $X$ is a placeholder for either $C$ or $D$.
Notably, the Kronecker-delta structure arises because the interactions mediating electron-electron attraction are approximated by single-boson exchange, with negligible dependence on fermionic momentum. The spatial Kronecker-delta functions further imply that the vertex in real-space has a particularly simple structure: it is block-diagonal with non-zero values only for $|\bvec{r}|=|\bar{\bvec{r}}|$. Additionally, from \cref{eq::PfromC}, we infer that the pairing vertex decays as a function of distance at the same rate as the underlying fluctuation, implying that the stronger a fluctuation is peaked in momentum, the longer-ranged the associated interaction becomes. This can be utilized to extract information about the pairing from experimental data, e.g.,~neutron scattering~\cite{PhysRevLett.122.047004}. 

For later considerations, it is instructive to consider the particle-particle vertex in the singlet~(s) and triplet~(t) representations, which follows from the physical spin channels (cf.~\cref{app::form}):
\begin{equation}
\label{eq:Vst}
    V^{s/t}(\bvec{r}, \bar{\bvec{r}}) = \Gamma^{s/t}(\bvec{r})\left[  \delta_{\bvec{r},-\bar{\bvec{r}}}  \pm  \delta_{\bvec{r},\bar{\bvec{r}}} \right]\,,
\end{equation}
where we introduced 
\begin{equation}
    \Gamma^{s/t}(\bvec{r}) \equiv \frac{1}{2}(C(\bvec{r}) \pm D(\bvec{r}))
\end{equation}
as a shorthand for the components of $V^{s/t}$.
Once $SU(2)$ is broken, the vertex is no longer diagonal in the singlet and triplet channels, which enlarges the eigenvalue problem one needs to solve~\footnote{When considering local spin-orbit coupling, one can use a pseudospin diagonalization~\cite{PhysRevB.106.064513}}.
The essential arguments about the real-space structure remain valid nonetheless.

\subsection{Pairing vertex eigenbasis}
\label{sec:pairing_eigbasis}
Having found that the pairing vertex $V^{s/t}$ is extremely sparse in the space spanned by the real-space lattice, it is natural to represent it in its eigenbasis. We therefore need to solve its eigenvalue equation:
\begin{align}
\label{eq:verteveq}
    \sum_{\bar{\bvec{r}} = \pm \bvec{r}} V^{s/t}_{\bvec{r}, \bar{\bvec{r}}} \cdot v^{s/t}_{\alpha, \bar{\bvec{r}}} = \epsilon^{s/t}_{\alpha} v^{s/t}_{\alpha, \bvec{r}}\,,
\end{align}
where $\alpha$ labels the eigenvalues and eigenvectors. Note that each $\alpha$ can also be  associated with a distance as each eigensystem has a defined $\bvec{r}$.
Solving this eigensystem, we can express the vertex in terms of the eigenvalues and eigenvectors:
\begin{equation}
    \label{eq:vert_eigvec}
    V^{s/t}_{\bvec{r}, \bar{\bvec{r}}} = \sum_{\alpha'} v^{s/t}_{\alpha', \bvec{r}} \cdot \epsilon^{s/t}_{\alpha'} \cdot v^{s/t,*}_{\alpha', \bar{\bvec{r}}} \delta_{|\bvec{r}|,|\bar{\bvec{r}}|}\,,
\end{equation}
where we explicitly included the constraint that the vertex is only non-zero if $\bvec{r}$ and $\bar{\bvec{r}}$ are on the same distance shell.

Since the vertex only couples pairs of $\pm \bvec{r}$ through Eq.~(\ref{eq:Vst}), the eigenvalue equation decomposes into many $2\times 2$ block-matrix eigenvalue equations. Picking an arbitrary $\bvec{r}$ and keeping in mind that the upper sign is for singlet and the lower one for triplet, each one of these equations has the form
\begin{align}
    \label{eq:eigen_gamma}
    \begin{pmatrix}
        \pm \Gamma^{s/t}_{\bvec{r}} & \Gamma^{s/t}_{\bvec{r}} \\
        \Gamma^{s/t}_{-\bvec{r}} & \pm \Gamma^{s/t}_{-\bvec{r}}
    \end{pmatrix}
    \begin{pmatrix}
        v^{s/t}_{\alpha,\bvec{r}} \\
        v^{s/t}_{\alpha,-\bvec{r}}
    \end{pmatrix}
    =
    \epsilon^{s/t}_{\alpha} 
    \begin{pmatrix}
        v^{s/t}_{\alpha,\bvec{r}} \\
        v^{s/t}_{\alpha,-\bvec{r}}
    \end{pmatrix} \,.
\end{align}
To formally solve these equations, we use that the vertex components $\Gamma$ 
have to be Hermitian and satisfy
\begin{equation}
    \label{eq:gamma_r_to_-r}
    \Gamma^{s/t}_{-\bvec{r}} = \left(\Gamma^{s/t}_{\bvec{r}}\right)^*.
\end{equation}
This condition allows us to simplify Eq.~(\ref{eq:eigen_gamma}) to
\begin{align}
    \label{eq::deteq}
    \begin{pmatrix}
        \pm \Gamma^{s/t}_{\bvec{r}} & \Gamma^{s/t}_{\bvec{r}} \\
        \left(\Gamma^{s/t}_{\bvec{r}}\right)^* & \pm \left(\Gamma^{s/t}_{\bvec{r}}\right)^*
    \end{pmatrix}
    \begin{pmatrix}
        v^{s/t}_{\alpha,\bvec{r}} \\
        v^{s/t}_{\alpha,-\bvec{r}}
    \end{pmatrix}
    =
    \epsilon^{s/t}_{\alpha} 
    \begin{pmatrix}
        v^{s/t}_{\alpha,\bvec{r}} \\
        v^{s/t}_{\alpha,-\bvec{r}}
    \end{pmatrix} \,.
\end{align}
The eigensystem is solved by the following representation of the eigenvectors:
\begin{align}
    \label{eq:smart_rep}
    \begin{pmatrix}
        {v}^{s/t}_{\alpha, \bvec r} \\
        {v}^{s/t}_{\alpha, -\bvec r}
    \end{pmatrix} &= \begin{pmatrix}
        {a}^{s/t}_{\alpha,\bvec{r}} + {b}^{s/t}_{\alpha,\bvec{r}} \\
        \pm {a}^{s/t}_{\alpha,\bvec{r}} \mp {b}^{s/t}_{\alpha,\bvec{r}}
    \end{pmatrix} \,,
\end{align}
where $a$ is an eigenfunction of the Hermitized interaction
\begin{align}
    \label{eq:herm_eigvalsh}
    \left( {  \Gamma}^{s/t}_{\bvec{r}} + \left(\Gamma^{s/t}_{\bvec{r}}\right)^* \right) {  a}_{\alpha,\bvec{r}}^{s/t} 
        = e^{s/t}_{\alpha} {a}_{\alpha,\bvec{r}}^{s/t}\,,
\end{align}
and $b$ is determined by the skew-Hermitized interaction acting on $a$:
\begin{align}
    \label{eq:antiherm}
    \left( {\Gamma}^{s/t}_{\bvec{r}} - \left(\Gamma^{s/t}_{\bvec{r}}\right)^*\right)  {a}_{\alpha,\bvec{r}}^{s/t} 
        = e^{s/t}_{\alpha} {b}_{\alpha,\bvec{r}}^{s/t}\,.
\end{align}
Utilizing these, we find $\epsilon^{s/t}_{\alpha} = \pm e^{s/t}_{\alpha}$, see \cref{app::eigenfkt} for the explicit derivation. Beyond these eigenfunctions with non-trivial eigenvalues, there is a second set of eigenvectors, all with eigenvalue 0, which have the general form
\begin{align}
    \begin{pmatrix}
        { c}_{\alpha, \bvec{r}} \\
        \mp { c}_{\alpha, \bvec{r}}
    \end{pmatrix} \,,
\end{align}
where the elements $c_{\alpha, \bvec{r}}$ of the vector can be chosen arbitrarily. For simplicity, we choose them as binary vectors.
Notably, since these have eigenvalue $0$, we do not need to consider them when solving the gap equation. From a physical viewpoint, these eigenvectors represent states whose spin-symmetry does not match the one of the pairing interaction. Therefore, they cannot be stabilized. 

\subsection{Leveraging group theory}
\label{sec:group_theory}
Another tool we can use to isolate the role of the pairing interaction is group theory.
Ideally, we want to construct those eigenvectors which transform according to a specific irreducible representation (irrep) of the point-group of the lattice we are considering. To do so, we apply the fundamental projection theorem, stating that the projector $P_i$, associated to the irrep $i$ of a group $G$ composed of symmetry operations $g \in G$ and corresponding characters $\chi_i(g)$, is given by
\begin{equation}
\label{eq:proj}
    P_i = \frac{1}{|G|}\sum_{g\in G} \chi^*_i(g)\,g\,,
\end{equation}
where $|G|$ is the number of symmetry operations in the group $G$. We apply this projector only to the eigenvectors with non-trivial eigenvalues.
To construct the vectors, we first have to determine the transformation behaviour of $a$ and $b$. We therefore consider how the pairing vertex components transform under point group symmetries:
\begin{align}
    \label{eq:sym_op_main}
    (g {\Gamma})_{\bvec{r}} = { \Gamma}_{g\bvec{r}}\,.
\end{align}
Thus, we can reconstruct elements of $\Gamma(g\bvec{r})$ from $\Gamma(\bvec{r})$
and relate the eigenvectors and eigenvalues by invoking symmetries. 
In particular, taking Eq.~(\ref{eq:herm_eigvalsh}) and applying a symmetry as in Eq.~(\ref{eq:sym_op_main}), we arrive at
\begin{equation}
    { a}_{\bvec{r}}^{s/t} =  a_{g{\bvec{r}}}^{s/t}\,,
\end{equation}
and analogously for $b$. Importantly, all symmetry-related eigenvectors have identical eigenvalues. 

The symmetrized eigenvectors $\hat{v}_{\alpha, \bvec r}$ are constructed by picking a ${v}_{\alpha, \bvec{r}}$ on a given distance shell and applying to it the projectors $P_i$ corresponding to a specific irreducible representation $i$:
\begin{align}
    \hat{{ v}}_{i,\alpha, \bvec{r}}^{s/t} &= \frac{1}{|G|}\sum_{g\in G} \chi^*_i(g)\,(g{ v})_{\alpha, \bvec{r}}^{s/t} \\
    &=\frac{1}{|G|}\sum_{g\in G} \chi^*_i(g) \cdot {v}_{\alpha, g\bvec{r}}^{s/t}\,.
    \label{eq:symmeq}
\end{align}
We note that all the $\hat{{v}}_{i, \alpha, \bvec{r}}^{s/t}$ that were constructed starting from the same ${v}_{\alpha, \bvec{r}}^{s/t}$ have identical eigenvalues. Additionally, these eigenvalues have opposite signs between singlet and triplet. Therefore, the vertex is explicitly selective for the spin-symmetry of the gap function, but not fully selective for the irrep since there are degeneracies for different symmetrized eigenvectors constructed from the same starting ${v}_{\alpha, \bvec{r}}$. 

To summarize, starting from the assumption that the pairing interaction is mediated by fluctuating bosons which leads to an effective interaction of the form of~\cref{eq:approxF}, 
we can group the eigenvectors of the vertex such that they exclusively have support on a single distance shell, following from the block diagonal structure of the interaction. Furthermore, beyond the restricted real-space structure, the eigenfunctions are classified by the point-group symmetries that the system obeys. These symmetries introduce degeneracies between eigenvectors belonging to different irreducible representations, which are constructed from the same $v_{\alpha, \bvec{r}}^{s/t}$. In the extreme case in which all symmetrized eigenvectors on a given distance shell can be constructed from the same $(\bvec{r},\alpha)$ combination, they will all have the same eigenvalue. Therefore, the vertex is not fully symmetry selective. This implies that the irreducible representation in which the gap condenses has no direct correlation to the underlying bosonic fluctuations, i.e. knowing the gap does not necessarily imply knowledge about the pairing mechanism.

\subsection{Rewriting the gap equation}
\label{sec:analysis_loop}

Since the interaction is assumed to be frequency-independent, the inspection of Eqs.~(\ref{eq:lin_gap_eq}) and (\ref{eq:spinred}) shows directly that the gap function is frequency-independent as well. Thus, the sum over Matsubara frequencies can be pulled into the particle-particle propagator, defining it as
\begin{equation}
    \chi^{0}(\bvec{k}) = \sum_{\omega} G(\omega, \bvec{k}) G(-\omega, -\bvec{k})\,.
\end{equation}
Moreover, while the transformations discussed in the preceding subsections considerably simplify the representation of the pairing vertex, we now investigate whether the same simplifications can be carried over to the entire gap equation. To this end, we express the gap equation in real space, that is
\begin{align}
    \lambda { \Delta}^{s/t}_{\bvec{r}} = & -\sum_{\bvec{r}'\bvec{r}''}{  V}^{s/t}_{\bvec{r}, \bvec{r}'} \cdot { \chi}^{0}_{\bvec{r}', \bvec{r}''} \cdot { \Delta}^{s/t}_{\bvec{r}''} \,,
\end{align}
where we introduced the particle-particle propagator in real space:
\begin{equation}
    {\chi}^{0}_{\bvec{r}_1, \bvec{r}_2} = \sum_{\textbf{k}'}e^{i\bvec{k}' \cdot (\bvec{r}_1-\bvec{r}_2)} {\chi}^{0}(\bvec{k}')\,.
\end{equation}
The particle-particle propagator only depends on the difference $\bvec{r}_1-\bvec{r}_2$, but lacks the Kronecker-delta functions in real-space that we found for the vertex. Therefore, the propagator induces a mixing of different length scales. 
To make progress, we rewrite the equation in the basis of the symmetrized eigenfunctions of the pairing vertex, cf.~\cref{eq:verteveq}.
Performing this basis change for the bare two-particle susceptibilities yields
\begin{align}
    \chi^{0;s/t}_{\alpha,\beta;i,j} = & 
        \sum_{\bvec{r}'\bvec{r}''}\hat{{v}}^{s/t, *}_{i, \alpha, \bvec{r}'} \cdot \chi^0_{\bvec{r}', \bvec{r}''} \cdot \hat{{v}}^{s/t}_{j, \beta, \bvec{r}''}\,,
\end{align}
while for the gap function, it results in
\begin{equation}
    {\Delta}^{s/t}_{\bvec{r}} = \sum_{i',\alpha'} \Delta^{s/t}_{i',\alpha'} \cdot \hat{{v}}_{i',\alpha', \bvec{r}}^{s/t}\,.
\end{equation}
Combining these results, the linearized gap equation in this basis reads
\begin{equation}
    \lambda \Delta^{s/t}_{\alpha,i} = -\sum_{\beta,j} \epsilon_{\alpha,i}^{s/t} \cdot \chi^{0;s/t}_{\alpha,\beta;i,j} \cdot \Delta^{s/t}_{\beta,j}.
    \label{eq:what_we_solve}
\end{equation}
This transformation showsthat, while the pairing vertex is highly localized in nature, the particle-particle susceptibility induces a mixing between different points in space by coupling the eigenstates of the pairing vertex. Its kinetic nature leads to a preference for spreading the gap over different distance shells.

While solving for the eigenvalues and eigenvectors of the vertex is quite simple, the resulting generalized eigenvalue equation has \textit{a priori} the same complexity as the initial eigenvalue equation we started with. However, keeping in mind that the eigenfunctions of the vertex transform according to the irreps and that the loop is invariant under point-group symmetries, we can readily show that $\chi^{0;s/t}_{\alpha,\beta;i,j}$ is only non-zero if $i$ and $j$ belong to the same irreducible representation. Therefore, the gap equation becomes block diagonal, this time in blocks of functions belonging to the same irrep. Thus, for each irrep, we have to diagonalize a generalized eigenvalue equation of reduced size of the form
\begin{align}
    \lambda \Delta^{s/t}_{\alpha_n} = -\sum_{\beta_n} \epsilon^{s/t}_{\alpha_n} \cdot \chi^{0;s/t}_{\alpha_n,\beta_n} \cdot \Delta^{s/t}_{\beta_n}\,,
    \label{eq:gap2}
\end{align}
where $\alpha_n$ and $\beta_n$ are the indices labelling the eigenvectors belonging to the $n$-th irrep.

\section{Hubbard model on the square lattice}
\label{sec:hubbard}

We now apply the above reformulations to a simple example: the single-orbital square-lattice Hubbard model, given by
\begin{equation}
    \label{eq:single-band_Hubbard}
    \hat{H} = t \sum_{\langle i,j\rangle,\sigma} c_{i,\sigma}^{\dagger}c_{j,\sigma} + U \sum_i n_{i,\uparrow}n_{i,\downarrow}\,,
\end{equation}
with $t$ the nearest-neighbour hopping amplitude, $U$ the on-site Coulomb repulsion, $c^\dagger_{i,\sigma}$ ($c_{i,\sigma}$) a creation (annihilation) operator of an electron at site $i$ with spin $\sigma$, $n_{i,\sigma} \equiv c^\dagger_{i,\sigma}c_{i,\sigma}$ and $\langle i,j\rangle$ denotes a summation over nearest neighbours. In the following, we define the filling $n$ per site and spin, such that $n=0.5$ corresponds to the half-filled case.

We will present an analytic discussion of the different constituents of this model, which will be interwoven with numerical results. For this purpose, we perform random phase approximation (RPA) calculations at $T=0.015$ in units of $t$, for which previous results exist~\cite{PhysRevResearch.2.013108}. For the Matsubara summations appearing in the convolutions, we use the sparse-ir library~\cite{PhysRevB.96.035147, Wallerberger2023} and we used divERGe for the model setup~\cite{divERGe}.
This allows us to showcase how the drastically simplified superconducting gap equation and its solutions can be obtained, dissected and understood.

\subsection{The role of the pairing vertex}
\label{sec:hubbard_pp_vertex}
On the square lattice, the model has a $C_{4v}$ point-group symmetry. Therefore, together with Eq.~(\ref{eq:gamma_r_to_-r}), inversion symmetry implies that $\Gamma^{*} = \Gamma$. Using this property in the equations determining $a$ and $b$ (Eqs.~(\ref{eq:herm_eigvalsh}) and (\ref{eq:antiherm})), we find that $b=0$, $a$ can be chosen arbitrarily, and the eigenvalues in a given block $\bvec{r}$ are given as $\epsilon^{s/t}_{\alpha(\bvec{r})} = \pm 2\Gamma^{s/t}_{\bvec{r}}$, independent of $\alpha$. Thus the normalized eigenvectors all have the form
\begin{equation}
    v_{\alpha,\bvec{r}}^{s/t} = \frac{1}{\sqrt{2}}
    \begin{pmatrix}
        1 \\
        \pm 1
    \end{pmatrix}\,.
\end{equation}
By performing the symmetrization using the projectors onto the irreducible representations (irreps) of the point group, we obtain the symmetric eigenfunctions $\hat{v}$. For a tabulated list, see Ref.~\cite{lichtenstein2018functional}. The $C_{4v}$ point-group symmetry has five irreps, of which $A_1$, $A_2$, $B_1$ and $B_2$ belong to the singlet channel, as they are even parity, while $E$ ($p$-wave) belongs to the triplet channel, as it is odd parity. In the following, we will focus on the $A_1$ ($s$-wave), $B_1$ ($d_{x^2-y^2}$) and $B_2$ ($d_{xy}$) for the singlet irreps, because the $A_2$ irrep appears only starting at the fourth nearest neighbour shell and never was the leading instability in our analysis.
Again, their respective eigenvalues are $\epsilon^{s/t}_{\alpha,\bvec{r}} = \pm 2\Gamma^{s/t}_{\bvec{r}}$, meaning that, on each distance shell fully connected by the $C_{4v}$ symmetry, all even/odd irreps have the same eigenvalue. Further, the triplet eigenvalues have opposite sign of the singlet eigenvalues. 

To illustrate this point more clearly, let us consider the pairing vertex on the nearest-neighbour distance shell using the form given in \cref{eq:Vst}:
\begin{align}
\label{eq:vert_sb}
    V^{s/t}_{\bvec{r}, \bar{\bvec{r}}} &= \Gamma^{s/t}_{\bvec{r}} \left[ \delta_{\bvec{r},-\bar{\bvec{r}}}  \pm \delta_{\bvec{r},\bar{\bvec{r}}} \right] \\
    &\equiv \left[ V^{s/t}_{0, 0} \oplus 
        \begin{pmatrix}
        \pm \Gamma^{s/t}_{\hat{\bvec{x}}} & 0 & 0 & \Gamma^{s/t}_{\hat{\bvec{x}}} \\
        0 & \pm \Gamma^{s/t}_{\hat{\bvec{y}}} & \Gamma^{s/t}_{\hat{\bvec{y}}} & 0\\
        0 & \Gamma^{s/t}_{-\hat{\bvec{y}}} & \pm \Gamma^{s/t}_{-\hat{\bvec{y}}} & 0\\
        \Gamma^{s/t}_{-\hat{\bvec{x}}} & 0 & 0 & \pm \Gamma^{s/t}_{-\hat{\bvec{x}}}
    \end{pmatrix} \oplus ... \right] \nonumber
\end{align}
where the equation with $+$ ($-$) corresponds to the singlet $s$ (triplet $t$) channel. To represent the function as a matrix, we labelled each of the lattice vectors $\bvec{r}$ by an index that ordered increasing length to fully reveal the block structure of the matrix. The sorting within each block is arbitrary.

\begin{figure*}[!t]
    \centering
    \includegraphics[width=\linewidth]{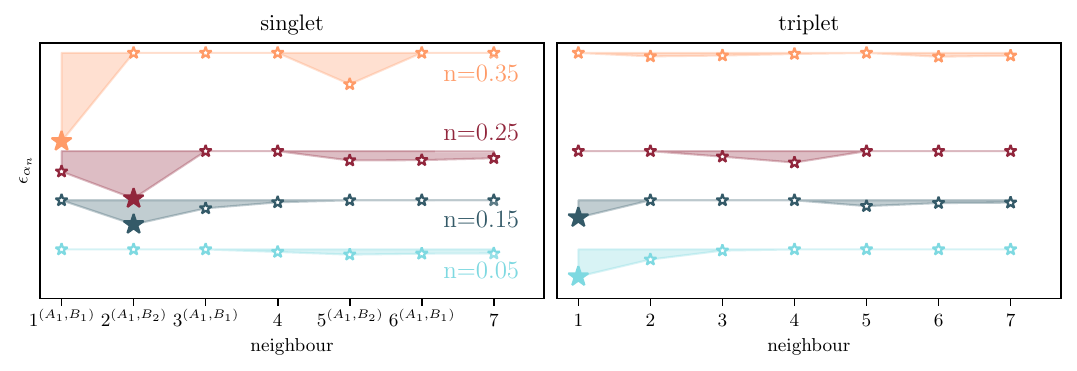}
    \caption{Eigenvalues of the pairing vertex of the square lattice Hubbard model in the singlet and triplet channel as a function of orbital filling (colour coded) and distance at $U/t=1.5$. Different fillings are offset to be better distinguishable and repulsive components are set to zero for better visibility. The most attractive component at each filling is marked by a filled marker. If there is no clear leading component between singlet and triplet, we mark both (the only such case here is $n=0.15$). The shading under each curve is a guideline to the eye for gauging relative strength of the vertex eigenvalues. Note that in the singlet sector, not every irrep is present in every distance shell, thus, we explicitly write the specific irreps for each distance as superscripts. If no superscript is given, all irreps are present. 
    }
    \label{fig:vertex_ev}
\end{figure*}

As discussed above, for each pair of lattice vectors $\pm\bvec{r}$, we have a disconnected block and the matrices within these blocks have an anti-diagonal and a diagonal contribution due to the Kronecker-deltas $\delta_{\bar{\bvec{r}}, \pm \bvec{r}}$ found in \cref{eq:Vst}. Furthermore, the elements within these blocks are related by symmetry. For the $|\bvec r|=1$ shell, the pairing interaction is given by $\Gamma^{s/t}_{|\bvec{r}|=1} = (C(|\bvec{r}|=1) \pm D(|\bvec{r}|=1))/2$, where $C(|\bvec r|=1)$ and $D(|\bvec r|=1)$ are numbers.
Inserting this into the general eigenvalues we derived above, we find in the singlet channel that the even-parity solutions (for example extended $s$-wave and $d_{x^2-y^2}$-wave) have identical eigenvalues ($2\Gamma^{s}$), while the $p$-wave solution has a vanishing eigenvalue (as expected because an odd-parity solution is not allowed in the singlet channel). In the triplet channel, we find the inverted picture: there are two $p$-wave solutions that have the same eigenvalues ($-2\Gamma^{t}$), while the two even-parity solutions have vanishing eigenvalues.

The sign of $\Gamma^{s/t}$ determines which channel between singlet or triplet will be favoured and that sign is controlled by the momentum structure of $C(\bvec{q})$ and $D(\bvec{q})$. For example, suppose we neglect $D(\bvec{q})$, if $C(\bvec{q})$ is delta-peaked at $(\pi,\pi)$, $\Gamma^s = \Gamma^t = -1$ thus favouring singlet superconductivity, as naively expected near an antiferromagnetic instability. Conversely, if $C(\bvec{q})$ is delta-peaked at $(0,0)$, $\Gamma^s = \Gamma^t = 1$ and triplet superconductivity dominates, as expected near a ferromagnetic instability~\cite{Berk, cao2024toymodel2dimensionalspinfluctuationinduced}. 

The eigenvalues of the RPA vertex at $U/t=1.5$ on the first few neighbours are visualized in \cref{fig:vertex_ev}. As expected, we find that if multiple irreps in the singlet channel exist on the same distance shell, they share their eigenvalues. Analogously, we find that the triplet channel irreps have opposite sign to them, which manifests in one channel having a finite value and the other being zero, since repulsive components are set to zero for plotting purposes. Furthermore, as we tune the filling, we essentially shift the leading peaks of $C(\bvec{q})$ and $D(\bvec{q})$, which is reflected in the change of the leading attraction of the pairing vertex.

With this information, we can already anticipate that the superconducting order close to half filling, where the magnetic fluctuations are antiferromagnetic, starts out dominantly on nearest neighbours in the singlet channel . Upon lowering the filling, we expect the order to move to the second nearest neighbour as  attraction on the nearest neighbours is lost in both singlet and triplet component. Finally, at small fillings we expect a triplet order dominantly on the nearest-neighbours, as the magnetic fluctuations are ferromagnetic in this situation. However, the vertex alone cannot determine which of the singlet irreps will be preferred.  

\begin{table}[]
    \centering
    \begin{tabular}{cccc}
        \; \textbf{Filling $n$} \; & \; \textbf{Neighbour} \; & \; \textbf{Spin} \; & \; \textbf{irrep} \;
        \\
        \hline
         $0.35$ & 1 & $s$ & A$_1$ or B$_1$  \\
         $0.25$ & 2 & $s$ & A$_1$ or B$_2$  \\
         $0.15$ & 2 & $s$ & A$_1$ or B$_2$  \\
         $0.05$ & 1 & $t$ & E
    \end{tabular}
    \caption{Preferred symmetry expected based on the eigenvalue evaluation of the pairing vertex shown in Fig.~\ref{fig:vertex_ev}, for $U/t=1.5$ and various values of $n$.}
    \label{tab:expected_sym_from_vertex}
\end{table}

\begin{figure*}[!htb]
    \centering
    \includegraphics[width=\linewidth]{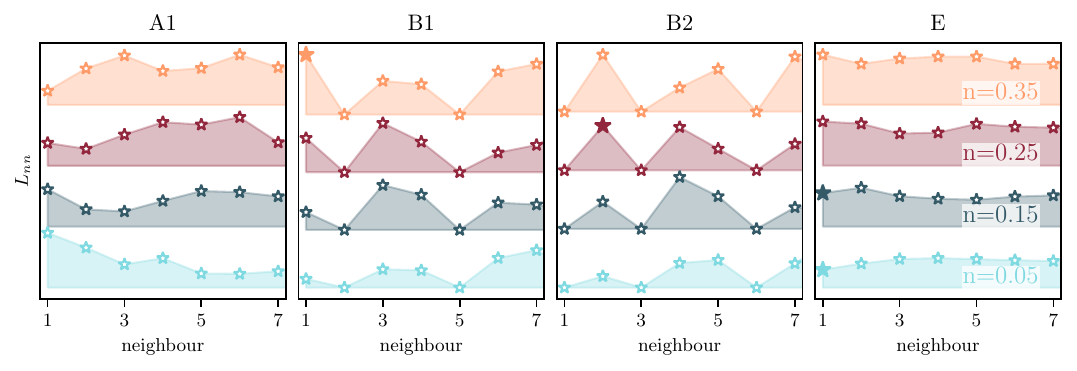}
    \caption{Diagonal component of the non-interacting particle-particle propagator $L$ (Eq.~\ref{eq::gapff}) in the eigenbasis of the vertex for different fillings (colour coded). Different fillings are offset to be better distinguishable. Each panel displays the results for a given irrep. Distance shells on which an irrep has no support are set to zero. The shading is a guideline to the eye. At each filling, we highlight the leading irrep on the preferred distance shell of the vertex by a filled marker.
    }
    \label{fig:loop_dist}
\end{figure*}

This non-selectivity of the vertex is in strong contrast to earlier works analyzing the structure of the pairing vertex to determine the leading symmetry~\cite{Baranov1992, PhysRevB.46.11163}. Here, details matter strongly: If we consider the vertex only on the Fermi surface, i.e., constraining the momenta, the block-structure of the vertex breaks down as we assign zero weight to most of the $\bvec{k}$-points. In other words, the Fourier transformation that gives rise to the Kronecker-delta structure is modified and no longer yields Kronecker deltas.
This means that we essentially move weight between different components in the decomposition into symmetrized form factors. 
Consequently, the Fermi-surface restriction will create a preference to a specific irrep determined by the Fermi-surface topology, even though the vertex itself is not be symmetry-selective. We believe this is the reason why Refs.~\citenum{Baranov1992} and \citenum{PhysRevB.46.11163} found a preferred symmetry as both works restricted the analysis to the Fermi surface. Note, that our discussion relies on the single-boson exchange nature of the mediating fluctuations, thus, including fermionic momentum dependencies  will break the non-selectivity of the pairing vertex with regard to a specific irrep. Nonetheless, a similar leading argument should hold to leading order whenever the fluctuations are sufficiently close to the single-boson picture.

As described above, in the general setting, the eigenfunctions of the pairing vertex are proportional to the irreducible functions of the point-group. In momentum-space, these become the lattice harmonics, with the prefactor given by their normalization. Thus, the vertex in momentum-space in its eigenbasis is given by
\begin{equation}
    \label{eq:sb_vk}
    V^{s/t}(\bvec{k}_1,\bvec{k}_2) = \sum_\alpha \epsilon_{\alpha}^{s/t} f_{\alpha}(\bvec{k}_1) f_{\alpha}(\bvec{k}_2)\,,
\end{equation}
with $f_{\alpha}$ being the $\alpha$-th lattice harmonic~\cite{Husalm, lichtenstein2018functional} and $\epsilon_{\alpha}^{s/t}$ vanishing for harmonics that are inconsistent with the momentum-parity imposed by the singlet/triplet nature of the channel involved. With these analytic eigenfunctions at hand, we now proceed with the analysis.

\subsection{The role of the bare pairing propagator}
\label{sec:hubbard_loop}
Now that we have established that the vertex is not symmetry-selective in our model, let us turn our attention to the only other constituent of the gap equation: the bare particle-particle propagator $\chi^0$.
As shown in Sec.~\ref{sec:analysis_loop}, the particle–particle propagator couples eigenstates of the vertex at different length scales within the same irrep of the point group.
In the single-band case, analytically evaluating the internal Matsubara sum at zero bosonic momentum leads to
\begin{align}
    \chi^0(\bvec{k}) = \frac{1-n_f(\epsilon_{\bvec{k}})-n_f(\epsilon_{-\bvec{k}})}{\epsilon_{\bvec{k}} + \epsilon_{-\bvec{k}}}\,,
\end{align}
where $n_f$ is the Fermi-Dirac function and $\epsilon_{\bvec k}$ is the non-interacting dispersion. Notably, one can show that, in this case, the loop is strictly positive (in general it is only positive semi-definite) and symmetric in momentum space. 
Using \cref{eq:sb_vk} and the completeness of the vertex eigenfunctions, we can rewrite the gap equation, \cref{eq:gap2}, in the basis of lattice harmonics, resulting in
\begin{align}
\label{eq::gapff}
    \lambda\Delta^{s/t}_n = -\epsilon^{s/t}_n \sum_{m} 
    \underbrace{ \sum_{\bvec{k}'} f^{s/t}_{n}(\bvec{k}^{\,\prime})\chi^0(\bvec{k}^{\,\prime})f^{s/t}_m(\bvec{k}^{\,\prime})}_{L^{s/t}_{nm}} \Delta^{s/t}_m\,. 
\end{align}
We recall that $L_{nm}=0$ if $n$ and $m$ belong to different irreps, and that $L$ is an Hermitian matrix. 

Considering \cref{eq::gapff}, there are two contributions to the kernel: $\epsilon^{s/t}_n$ and $L_{nm}$.
While $\epsilon^{s/t}_n$ is differentiating singlet and triplet channels and the distance shells, it does not distinguish between different symmetries. $L_{nm}^{s/t}$, on the other hand, depends on the spin channel implicitly, through the restriction of the set of basis functions we consider. Furthermore, since $\chi^0(\bvec{k})$ is strictly positive, we know from Bochner's theorem~\cite{bochner2005harmonic} that its Fourier-transformation is positive definite, implying that its eigenvalues are real and positive. Since $L_{nm}$ is derived from $\chi^0(\bvec{r}_1-\bvec{r}_2)$ via a unitary transformation, the eigenvalues of the two are identical and always positive. Therefore, it cannot change the singlet-triplet hierarchy on a given distance shell. Instead, the particle-particle propagator determines which irrep is preferred. These statements apply to any single-band model with inversion symmetry. 

As no coupling between the symmetry sectors is allowed, this implies that, to leading order, the sector maximizing the overlap with the symmetry projected particle-particle loop will be the preferred order. Thus, we expect for the single-band model that:
\begin{enumerate}
    \item The vertex $V^{s/t}$ determines the distances on which the gap is most prominent and whether a singlet or triplet gap forms, as discussed above and summarized Table~\ref{tab:expected_sym_from_vertex}.
    \item The particle-particle propagator $\chi^0$ determines which symmetry the gap function will obey.
\end{enumerate}
We stress that the distance and the symmetry can be non-trivially intertwined, as we will see below. 

Applying these findings to our numerical results for the non-interacting particle-particle loop presented in \cref{fig:loop_dist}, we can now determine what order we expect:
\begin{itemize}
    \item At the largest filling considered, $n=0.35$, the vertex analysis suggests a nearest-neighbour singlet superconductor with either $A_1$ or $B_1$ symmetry. Then, the bare propagator analysis indicates that $B_1$ has the larger contribution of the two for the nearest-neighbour shell $L_{11}$, making it the expected instability. This also fits with the intuition that the irrep which gaps out the Fermi surface most efficiently will be realized.
    \item At the smallest filling considered, $n=0.05$, the vertex analysis already established the superconducting gap should be a nearest-neighbour triplet in the irrep $E$.
    \item In the intermediate filling regime, the vertex analysis predicts a second nearest-neighbour singlet state of either $A_1$ or $B_2$ irrep. The particle-particle loop suggests, based on the second nearest neighbour contribution $L_{22}$, the $B_2$ irrep as leading for $n=0.15$ and $n=0.25$.
\end{itemize}Therefore, based on this analysis, we expect these three orders  to appear in the superconducting phase diagram in the weak coupling regime.

\subsection{Solving the gap equation}

\begin{figure}
    \centering
    \includegraphics[width=\linewidth]{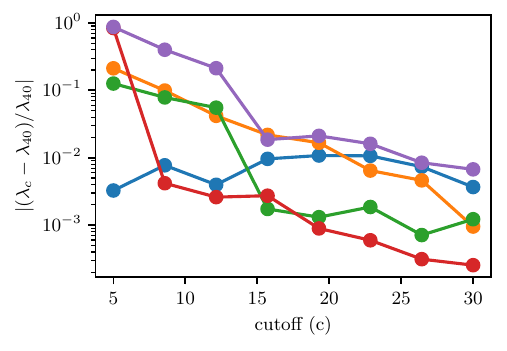}
    \caption{Relative error of the five leading eigenvalues of the gap equation as a function of the distance cutoff. We only show the eigenvalues in the A$_1$ irrep at $n=0.35$, $T=0.001$ and $U=2.5$. Each eigenvalue is plotted in a different colour for better distinguishability. We observe rapid convergence as a function of the cutoff. As a reference, we compare to the solution of the gap equation at cutoff $c=40$.
    }
    \label{fig::convergence}
\end{figure}

The inspection of the pairing vertex and of the bare pairing susceptibility allowed us to make reasonable predictions about the leading orders, without having to explicitly solve the gap equation. In this section, we numerically solve the gap equation to compare with our analysis. Accordingly, we solve the gap equation for the square-lattice Hubbard model following the recipe described in Sec.~\ref{sec:analysis_loop}. We stress that, while we need a large momentum resolution to calculate the particle-particle loop, we can truncate the maximal distance considered in the gap equation due to the short-rangedness of the vertex. In particular, we verified that a cutoff of $30$ lattice spacings is sufficiently large by checking convergence of the leading eigenvalues as a function of the cutoff, see~\cref{fig::convergence}. For these convergence runs, we worked at a lower temperature of $T=0.001$, which in principle worsens the convergence and thus provides a conservative test over a larger parameter space. The truncation of the gap equation greatly reduces the size of the matrix we have to diagonalize. In our case, the kernel's linear dimension was reduced from $1500^2$ to $688$ in the triplet channel. 

\begin{figure*}
    \centering
    \includegraphics[width=\linewidth]{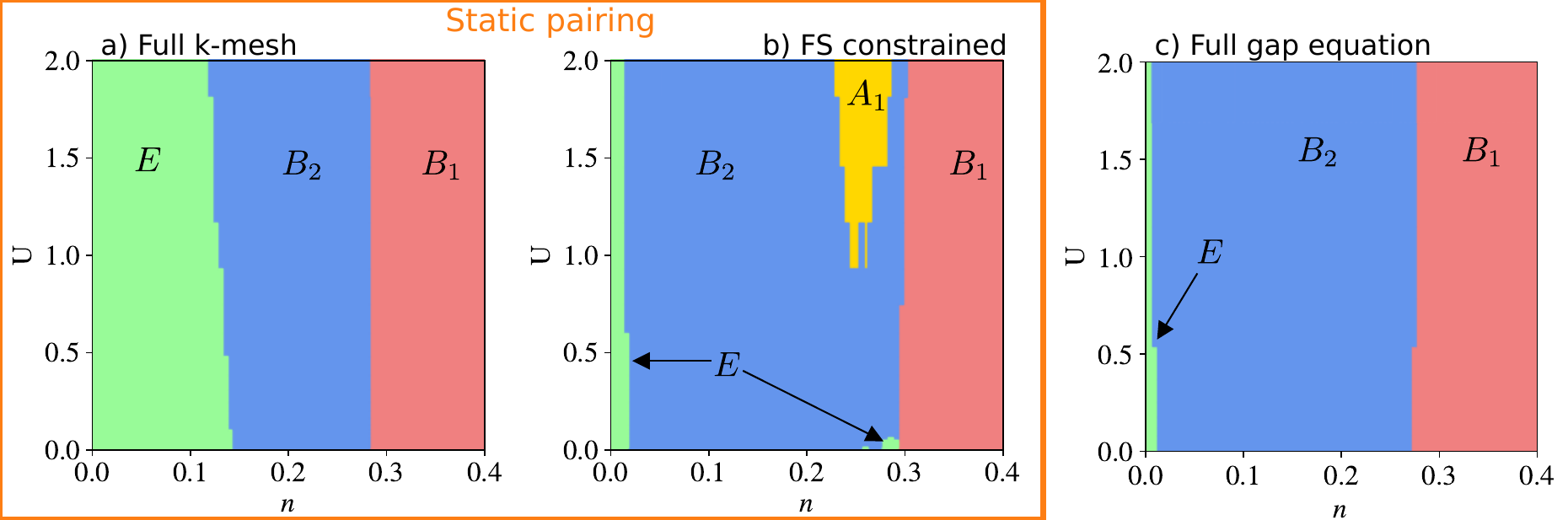}
    \caption{Solutions of the gap equation approximating the vertex as static or dynamic. The static solution on the full Brillouin zone is shown in panel a), the static solution constrained to the Fermi surface is shown in panel b), and the solution of the full dynamic gap equation is shown in panel c). In the static cases, we solve \cref{eq:what_we_solve} while in panel c) we keep the full frequency dependence of both pairing vertex and bare particle-particle propagator. We calculate the pairing vertex within RPA as a function of $U$ and filling $n$ at $T=0.015$. Regions of solutions belonging to different irreps are colour coded. The differences stem from the different ways momenta are treated in the solution of the gap equation and the respective treatment of the dynamic part of the pairing interaction.}
    \label{fig::pd}
\end{figure*}

The resulting phase diagram is presented in \cref{fig::pd}a). It is in agreement with our simple analysis performed in Sec.~\ref{sec:hubbard_loop}, in the sense that every phase we predicted is present in the parameter regime we anticipated.
There is one detail which might be confusing at first glance: upon increasing the interaction strength, the $B_2$ region expands.
This effect can be understood qualitatively by inspecting the structure of the RPA pairing interaction:
\begin{equation}
    V \propto \left(1-U\chi^{0;ph}\right)^{-1}\,,
\end{equation}
where $\chi^{0;ph}$ is the non-interacting particle-hole susceptibility.
A larger interaction $U$ brings the denominator closer to its singular point at the leading momenta of the non-interacting particle-hole susceptibility $\chi^{0;ph}$, leading to sharper peaks of the interaction in momentum space. Therefore, the pairing interaction becomes increasingly long-range in real-space as we increase the bare interaction. While this explains why the $B_2$ phase (a second nearest-neighbour order) expands into the $E$ phase (a nearest-neighbour order), it poses the question of why this does not happen at the $B_1$ --- $B_2$ phase boundary. There, the sharp transition we observe stems from the pairing interaction being attractive in either the nearest neighbour $B_1$ or the next-nearest neighbour $B_2$, but not in both at the same time. Thus, changing the range does not prefer one of the orders since it does notaffect the point of the sign change. However, since this sign change means that the orders are less stable, we expect the phase diagram to be more sensitive to implementation details at this transition.

To highlight this point further, we also present the phase diagram obtained by constraining the momenta included in the solution of the gap equation to those at the Fermi level, a scheme which is commonly applied in the field~\cite{Abanov2003, Graser_2009, Maier_2009, Raghu_2010, Deng2015, PhysRevB.92.104505,PhysRevResearch.2.013108}. In particular, it ensures that we keep the Cooper-logarithm. The resulting phase diagram is shown in \cref{fig::pd}b). As expected, the two static approaches, panels a) and b), differ near phase transitions and at small fillings. In particular, the Fermi-surface constraint induces an $A_1$ order at larger U near $n=0.27$ and a triplet order at small $U$ around $n=0.29$.
This change is caused by the different approximations these schemes are build upon: 
The introduction of such a Fermi-surface constraint usually comes from an RG-type construction of the solution of the gap equation. Here, the high-energy contributions are integrated out by the RPA and the gap equation is then only solved on those degrees of freedom not yet treated in the RPA, i.e.,~the Fermi surface.
In contrast, solving the gap equation in the full momentum space is consistent with a one-shot Nambu-space calculation under the approximation of a static vertex. We stress that both are valid approaches and disagreements between the two approaches point towards a breakdown of the underlying approximations utilized to derive them. Similar arguments were recently discussed in Refs.~\cite{sarma2025conventionalpracticalmetallicsuperconductivity, cui2026selfconsistentgwtheorysuperconductivity} as well. 
In practice, the Fermi-surface constrained solver effectively reweights momenta which leads to shifting weight between different irreps. The full k-mesh solver neglects the frequency damping of the pairing and thus overweights contributions far from the Fermi-level. 
Note that beyond the intricacies discussed above, in the low-density limit we expect deviations compared to the exact solution~\cite{Deng2015}, because there the leading diagrammatic contribution is the pairing ladder, and the pairing glue is generated via the Kohn-Luttinger mechanism~\cite{KL,PhysRevB.48.1097, Hlubina, Takahashi1999, Fukazawa2002}. 

To judge which of the two static approaches approximates the true phase diagram at a given temperature more reliably, we solve the full frequency-dependent gap equation, the corresponding phase diagram is presented in \cref{fig::pd}c). We restrict it to the even-frequency solutions, as only these can be driven to an instability by the Cooper logarithm in the pairing channel.
We observe that, for small fillings, the Fermi-surface constrained approach reproduces the fully frequency-dependent solution. Indeed, solving the gap equation on the full \textbf{k}-mesh in the static approximation overestimates the extend of the $p$-wave phase, as the $p$-wave captures more weight away from the Fermi surface than the $d_{xy}$-wave.
For larger fillings, the full \textbf{k}-mesh with the static approximation is closer to the full solution. In this regime, the weight away from the Fermi surface becomes more important, due to the energetic proximity of the van Hove singularity and the non-flat density of states. This explains why in this regime, the full \textbf{k}-mesh solution is more accurate than the Fermi-surface constrained solution. 

At this point, we stress that what we map out are leading channels, whose leading eigenvalues are not strictly in the limit $\lambda \rightarrow 1$. For most of the phase diagram, the limit $\lambda \rightarrow 1$ is driven by the logarithmic divergence in the Cooper channel. The order is expected only at exponentially small temperatures. Since the Cooper-logarithm stems purely from the Fermi-level, this implies that if an order really only diverges in the $T \rightarrow 0$ limit, the Fermi-surface constrained solution is the correct way to approximate the $T=0$ phase diagram. Therefore, we expect the $T=0$ phase diagram in the strict weak coupling regime to be closer to \cref{fig::pd}b). If, however, $\lambda \rightarrow 1$ at finite temperature and the Fermi-surface is large, we expect the full \textbf{k}-mesh solution to give a more reliable approximation of the gap equation.

\section{Conclusion}
\label{sec:concl}
In this paper, we derived simplified equations for the eigenbasis of the pairing vertex of a $\bvec{q}=0$ superconductor under the assumption of a single-boson exchange mediated attraction. Transforming the linearized gap equation into this basis and using that the particle-particle propagator is block diagonal in it, we have introduced a conceptually simpler formulation of the determining equations of a superconductor. 
This simpler form of the equations reveals a large degeneracy of the eigenvalues of the vertex which implies that it is not fully selective to the specific irreducible representation of the point-group. Instead, the vertex sets the preferred spin-symmetry and ordering distance. 
To leading order, the irreducible representation of the superconducting gap is determined by the largest element of the particle–particle propagator within the different symmetry blocks.
The derived formulation has clear advantages: First, the matrix dimension of the eigenproblem is reduced to the number of basis functions belonging to a specific irreducible representation. Second, the decay of the vertex eigenvalues as a function of the distance provides a natural truncation scheme for the kernel. 
Finally, the two-step procedure enables a straightforward separation of the effects of the interaction and the particle-particle loop.

The presented formalism can be straightforwardly generalized to multi-orbital systems, where the analytic matrix diagonalization in \cref{eq::deteq} has to be carried out numerically. Similarly, inversion symmetry breaking and spin-orbit coupling can be included, as can retardation - the crucial ingredient is  that the attraction is mediated by interactions with a specific momentum structure.

\begin{acknowledgements}
The authors are grateful to A.~Georges, L.~Klebl, A.~Kreisel and N.~Witt for valuable discussions.
J.~P. and R.~V. acknowledge support by the Deutsche Forschungsgemeinschaft (DFG, German Research Foundation) for funding through projects QUAST-FOR5249 (449872909) (project P4) and TRR 288 (422213477) (project A05). 
The Flatiron Institute is a division of the Simons Foundation. The authors used Claude Code (Opus 5.5) for the implementation of the dynamic gap-equation solver and for revisions of the text. 
\end{acknowledgements}

\bibliography{bib}
\appendix

\appendix

\section{Two-particle vertex in the single-boson approximation}
\label{app:single-boson_vertex}

In this Appendix, we derive an expression of the two-particle vertex valid in the single-boson exchange approximation and used in the main text. In general, $F$ can be decomposed into the various diagrammatic channels~\cite{PhysRevB.98.075143}:
\begin{equation}
\begin{aligned}
    F_{o_1...o_4}&(K_1,K_2,K_3) = \Lambda_{o_1...o_4}(\{K_i\}) + P_{o_1...o_4}(\{K_i\})\\ &+ C_{o_1...o_4}(\{K_i\}) + D_{o_1...o_4}(\{K_i\})\,,
\end{aligned}
\end{equation}
where $P$ denotes the particle-particle channel,  $C$ is the crossed particle-hole channel,  $D$ is the direct particle-hole channel and $\Lambda$ denotes the fully irreducible vertex. Each of these channels can be parametrized in terms of a transfer momentum ($Q_x$ where the subscript denotes the channel) and two fermionic momenta ($K_x$ and $\bar{K}_x$ where the subscript denotes the channel):
\begin{align}
    &P: Q_p = K_1+K_2,\;K_p=K_1,\;\bar{K}_p = K_3\,, \\
    &C: Q_c = K_1-K_4,\;K_c=K_1,\;\bar{K}_c = K_3\,, \\
    &D: Q_d = K_1-K_3,\;K_d=K_1,\;\bar{K}_d = K_4\,,
\end{align}
where $K_4 = K_1 + K_2 - K_3$ by four-momentum conservation.
As mentioned above, we are considering superconducting states with $Q_p=0$, leading to $K_1 = -K_2$. This implies, in the particle-particle channel notation, $K_p = K_1 = K$ and $\bar{K}_p = K_3 = \bar{K}$. Furthermore, since we consider the attractive interactions to arise from a fluctuating boson, the three channels can be approximated as independent of their fermionic arguments, that is $X(Q_x,K_x,\bar{K}_x) \approx X(Q_x)$. Thus, we arrive at
\begin{align}
\label{eq:FinCD}
    F_{o_1...o_4}&(K,-K,\bar{K},-\bar{K}) = \\ & \Lambda_{o_1...o_4}(K,-K,\bar{K},-\bar{K}) \nonumber + P_{o_1...o_4}(0)+ \\&C_{o_1...o_4}(K + \bar{K}) + D_{o_1...o_4}(K -\bar{K}) \nonumber\,.
\end{align}
In the following, we incorporate the first two terms as an offset into $D$ and $C$, thus implicitly assuming the bare interaction to be of density-density type~\footnote{Which is for example true for a Hubbard $U$ or a Coulomb interaction.}. 

In spin- and charge-fluctuation mediated superconductivity, the independence of the channels with respect to fermionic momenta is exactly realized when $C$ and $D$ are constructed within the random phase approximation (RPA), starting from a momentum- and frequency-independent bare interaction~\cite{PhysRevResearch.2.013108}.

We stress that such a form can also arise approximately beyond weak coupling and captures the general physics of a single-boson exchange driven attraction~\cite{PhysRevB.100.155149, PhysRevResearch.4.013034}.
In the corresponding crossed component of the full vertex (\cref{eq:spinred}), we have an orbital swap and $\bar{K}$ goes to $-\bar{K}$, i.e.~$C$ and $D$ exchange their four-momentum dependence.
The last assumption we exploit is that the interaction is instantaneous, i.e.,~frequency-independent. This assumption is not necessary for the following analysis but again simplifies the notation. We can add the frequency arguments back into the equations at the end.

\section{Singlet/triplet representation of the two-particle vertex}
\label{app::form}
In this appendix, we explicitly derive \cref{eq:Vst}, starting from the single-boson-like form derived above. To do so, we transform from spin-space into the Pauli-matrix representation:
\begin{widetext}
\begin{align}
    V^{pp;\sigma^I \sigma^J}_{o_1...o_4}(\bvec{k}, \bvec{k}') 
        &= \frac{1}{2} \sum_{s_1...s_4} \sigma^I_{s_1,s_2} \sigma^J_{s_3,s_4} \Big[ \delta_{s_1,s_4} \delta_{s_2,s_3} (C_{o_1,o_2,o_3,o_4}(\bvec{k} + \bvec{k}') + D_{o_1,o_2,o_3,o_4}(\bvec{k} - \bvec{k}'))\\
         & \qquad \qquad \qquad \qquad \qquad       - \delta_{s_1,s_3} \delta_{s_2,s_4} (C_{o_1,o_2,o_4,o_3}(\bvec{k} - \bvec{k}') + D_{o_1,o_2,o_4,o_3}(\bvec{k} + \bvec{k}') )\Big] \nonumber \\
        &= \frac{1}{2} \delta_{I,J} \Big[ (C_{o_1,o_2,o_3,o_4}(\bvec{k} + \bvec{k}') + D_{o_1,o_2,o_3,o_4}(\bvec{k} - \bvec{k}')) \\
        & \qquad \qquad - (1 - 2 \delta_{y,I}) (C_{o_1,o_2,o_4,o_3}(\bvec{k} - \bvec{k}') + D_{o_1,o_2,o_4,o_3}(\bvec{k} + \bvec{k}') ) \Big] \\
    \implies 
    V^{pp;s/t}_{o_1...o_4}(\bvec{r}, \bar{\bvec{r}}) &= \left[ \underbrace{\frac{1}{2} \left(C_{o_1,o_2,o_3,o_4}(\bvec{r}) \pm D_{o_1,o_2,o_4,o_3}(\bvec{r})\right)}_{\Gamma^{s/t}_{o_1,o_2,o_3,o_4}(\bvec{r})}\delta_{\bvec{r},-\bar{\bvec{r}}} + \underbrace{\frac{1}{2} \left(D_{o_1,o_2,o_3,o_4}(\bvec{r})\pm C_{o_1,o_2,o_4,o_3}(\bvec{r})\right)}_{\pm \Gamma^{s/t}_{o_1,o_2,o_4,o_3}(\bvec{r})} \delta_{\bvec{r},\bar{\bvec{r}}} \right] 
\end{align}
As expected from $SU(2)$ symmetry, the vertex is diagonal in the Pauli-matrix basis. Furthermore, we have two different types of contributions, the diagonal and anti-diagonal differing by a $\pm$. We identify $V^{pp;\sigma^y \sigma^y}$ as the singlet component and the other diagonal elements as the triplet components. Once $SU(2)$ is broken, the vertex is not diagonal in this basis anymore which only enlarges the eigenvalue problem one needs to solve as triplet and singlet components are allowed to couple. The essential arguments about real-space structure remain valid nonetheless. 

\section{Derivation of the eigenfunction}
\label{app::eigenfkt}
In this appendix, we derive the eigenfunctions and eigenvalues of the vertex. Accordingly, we recall \cref{eq::deteq}:
    \begin{align}
    \begin{pmatrix}
        \pm \Gamma^{s/t}_{\bvec{r}} & \Gamma^{s/t}_{\bvec{r}} \\
        \left(\Gamma^{s/t}_{\bvec{r}}\right)^* & \pm \left(\Gamma^{s/t}_{\bvec{r}}\right)^*
    \end{pmatrix}
    \begin{pmatrix}
        v^{s/t}_{\alpha,\bvec{r}} \\
        v^{s/t}_{\alpha,-\bvec{r}}
    \end{pmatrix}
    =
    \epsilon^{s/t}_{\alpha} 
    \begin{pmatrix}
        v^{s/t}_{\alpha,\bvec{r}} \\
        v^{s/t}_{\alpha,-\bvec{r}}
    \end{pmatrix} \,.
\end{align}
Multiplying out the left-hand side and inserting the decomposition proposed in \cref{eq:smart_rep} results in
\begin{align}
    \begin{pmatrix}
        \pm \Gamma^{s/t}_{\bvec{r}} ({a}^{s/t}_{\alpha,\bvec{r}} + {b}^{s/t}_{\alpha,\bvec{r}}) + \Gamma^{s/t}_{\bvec{r}} (\pm {a}^{s/t}_{\alpha,\bvec{r}} \mp {b}^{s/t}_{\alpha,\bvec{r}}) \\
        \left(\Gamma^{s/t}_{\bvec{r}}\right)^*  ({a}^{s/t}_{\alpha,\bvec{r}} + {b}^{s/t}_{\alpha,\bvec{r}}) \pm \left(\Gamma^{s/t}_{\bvec{r}}\right)^*  (\pm {a}^{s/t}_{\alpha,\bvec{r}} \mp {b}^{s/t}_{\alpha,\bvec{r}})
    \end{pmatrix}
    &=
    \epsilon^{s/t}_{\alpha} 
    \begin{pmatrix}
        {a}^{s/t}_{\alpha,\bvec{r}} + {b}^{s/t}_{\alpha,\bvec{r}} \\
        \pm {a}^{s/t}_{\alpha,\bvec{r}} \mp {b}^{s/t}_{\alpha,\bvec{r}}
    \end{pmatrix} 
    \\
    \Leftrightarrow 
    \begin{pmatrix}
        \pm  2 \Gamma^{s/t}_{\bvec{r}} {a}^{s/t}_{\alpha,\bvec{r}} \\
        2\left(\Gamma^{s/t}_{\bvec{r}}\right)^*  {a}^{s/t}_{\alpha,\bvec{r}}
    \end{pmatrix}
    &=
    \epsilon^{s/t}_{\alpha} 
    \begin{pmatrix}
        {a}^{s/t}_{\alpha,\bvec{r}} + {b}^{s/t}_{\alpha,\bvec{r}} \\
        \pm {a}^{s/t}_{\alpha,\bvec{r}} \mp {b}^{s/t}_{\alpha,\bvec{r}}
    \end{pmatrix} 
\end{align}
At this point, we add a constructive zero:
\begin{align}
    \begin{pmatrix}
        \pm  2 \Gamma^{s/t}_{\bvec{r}} {a}^{s/t}_{\alpha,\bvec{r}}\pm  \left(\Gamma^{s/t}_{\bvec{r}}\right)^* {a}^{s/t}_{\alpha,\bvec{r}} \mp  \left(\Gamma^{s/t}_{\bvec{r}}\right)^* {a}^{s/t}_{\alpha,\bvec{r}} \\
        2\left(\Gamma^{s/t}_{\bvec{r}}\right)^*  {a}^{s/t}_{\alpha,\bvec{r}} +  \left(\Gamma^{s/t}_{\bvec{r}}\right) {a}^{s/t}_{\alpha,\bvec{r}} -  \left(\Gamma^{s/t}_{\bvec{r}}\right) {a}^{s/t}_{\alpha,\bvec{r}}
    \end{pmatrix}
    &=
    \epsilon^{s/t}_{\alpha} 
    \begin{pmatrix}
        {a}^{s/t}_{\alpha,\bvec{r}} + {b}^{s/t}_{\alpha,\bvec{r}} \\
        \pm {a}^{s/t}_{\alpha,\bvec{r}} \mp {b}^{s/t}_{\alpha,\bvec{r}}
    \end{pmatrix} \\
    \Leftrightarrow 
    \begin{pmatrix}
        \pm (\Gamma^{s/t}_{\bvec{r}} + \left(\Gamma^{s/t}_{\bvec{r}}\right)^*) {a}^{s/t}_{\alpha,\bvec{r}}\pm (\Gamma^{s/t}_{\bvec{r}} - \left(\Gamma^{s/t}_{\bvec{r}}\right)^*) {a}^{s/t}_{\alpha,\bvec{r}} \\
        (\Gamma^{s/t}_{\bvec{r}} + \left(\Gamma^{s/t}_{\bvec{r}}\right)^*) {a}^{s/t}_{\alpha,\bvec{r}} - (\Gamma^{s/t}_{\bvec{r}} - \left(\Gamma^{s/t}_{\bvec{r}}\right)^*) {a}^{s/t}_{\alpha,\bvec{r}}
    \end{pmatrix}
    &=
    \epsilon^{s/t}_{\alpha} 
    \begin{pmatrix}
        {a}^{s/t}_{\alpha,\bvec{r}} + {b}^{s/t}_{\alpha,\bvec{r}} \\
        \pm {a}^{s/t}_{\alpha,\bvec{r}} \mp {b}^{s/t}_{\alpha,\bvec{r}}
    \end{pmatrix} \\
\end{align}
Lastly we use the definitions of $a$ and $b$ ( \cref{eq:herm_eigvalsh} and \cref{eq:antiherm}):
\begin{align}
    \begin{pmatrix}
        \pm e_{\alpha, \bvec{r}}^{s/t} {a}^{s/t}_{\alpha,\bvec{r}}\pm e_{\alpha, \bvec{r}}^{s/t} {b}^{s/t}_{\alpha,\bvec{r}} \\
        e_{\alpha, \bvec{r}}^{s/t} {a}^{s/t}_{\alpha,\bvec{r}} - e_{\alpha, \bvec{r}}^{s/t} {b}^{s/t}_{\alpha,\bvec{r}}
    \end{pmatrix}
    =\pm e_{\alpha, \bvec{r}}^{s/t} 
    \begin{pmatrix}
         {a}^{s/t}_{\alpha,\bvec{r}}+ {b}^{s/t}_{\alpha,\bvec{r}} \\
        \pm {a}^{s/t}_{\alpha,\bvec{r}} \mp  {b}^{s/t}_{\alpha,\bvec{r}}
    \end{pmatrix}
    &=
    \epsilon^{s/t}_{\alpha} 
    \begin{pmatrix}
        {a}^{s/t}_{\alpha,\bvec{r}} + {b}^{s/t}_{\alpha,\bvec{r}} \\
        \pm {a}^{s/t}_{\alpha,\bvec{r}} \mp {b}^{s/t}_{\alpha,\bvec{r}}
    \end{pmatrix}
\end{align}
such that we arrive at $\epsilon^{s/t}_{\alpha} = \pm e_{\alpha, \bvec{r}}^{s/t}$ as given in the main text.
\end{widetext}
\end{document}